\documentclass[11pt,a4paper]{article}
\usepackage{anyfontsize}
\usepackage{colortbl}  
\usepackage{xcolor}     
\usepackage[autostyle]{csquotes}
\usepackage[margin=2.5cm]{geometry}
\usepackage{graphicx}
\usepackage{authblk}
\usepackage[hidelinks]{hyperref}
\usepackage{amsmath} 
\usepackage{siunitx}         
\usepackage{chemformula}     
\usepackage{booktabs}    
\usepackage{steinmetz}
\usepackage{caption}
\graphicspath{{./Images/}}

\usepackage[
  backend=biber,
  style=numeric-comp,
  sorting=none,
  giveninits=true,
]{biblatex}

\AtEveryBibitem{\clearfield{pages}}
\renewbibmacro*{in:}{}
\begin{document}

\title{Nanostructured multi-mode optical fiber SERS probes using self-assembly of gold nanoparticles from atmospheric plasma synthesis}

\author[1,2]{Anna Roccaforte}

\affil[1]{Department of Physics and Astronomy ``G. Galilei'', University of Padua, Padua, Italy}
\affil[2]{Padova Neuroscience Center, University of Padua, Padua, Italy}

\author[1]{Ehsan Shakerinasab}

\author[1]{Clara Zaccaria}

\author[1]{Chiara Guidolin}

\author[1]{Riccardo Fiorotto}

\author[1]{Giacomo Cogo }

\author[3]{Claudia Longo}
\affil[3]{Department of Chemical Sciences, University of Padua, Padua, Italy}
\affil[*] {Jointly supervised this work}
\author[1]{Boris Kalinic$^{*,}$}

\author[1]{Alessandro Patelli$^{*,}$}

\author[1,2]{Filippo Pisano$^{*,}$}

\date{}

\maketitle 
\vspace{-1.25 cm}
\begin{center}
{\footnotesize
\noindent \textit{Correspondence:}\\ \nolinkurl{anna.roccaforte@phd.unipd.it}, \nolinkurl{boris.kalinic@unipd.it}\\ \nolinkurl{alessandro.patelli@unipd.it}, \nolinkurl{filippo.pisano@unipd.it}}
\end{center}

\begin{abstract}
Fiber-based surface-enhanced Raman spectroscopy (SERS) is attracting increasing attention as a promising approach for remote, label-free, molecular spectroscopy. However, existing strategies for producing SERS-active fibers still struggle to provide accessible, scalable and versatile fabrication methods.
To address these limitations, we present an approach based on low-temperature atmospheric plasma synthesis of uncapped gold nanoparticles and on a scalable integration onto multimode optical fiber tips.
We describe the fabrication strategy and the morphology of the nanostructured fiber tips, using FDTD simulations to investigate the electromagnetic enhancement properties and quantitatively describe the role of interparticle interactions considering their spatial arrangement. We demonstrate that our probes can detect rhodamine 6G at concentrations down to 100 nM, with both excitation and signal collection performed through the fiber.
As our approach enables fiber-SERS probes without lithographic nanopatterning, added nanoparticle capping agents, or high-temperature processing, we view it as a promising contribution towards real-world applications of SERS through fiber.
\end{abstract}

\section{Introduction}
Surface-enhanced Raman spectroscopy (SERS) combines the molecular specificity of vibrational spectroscopy with the strong electromagnetic field enhancement generated at the surface of plasmonic structures, enabling label-free detection of analytes down to extremely low concentrations~\cite{42sersreview,38aufe,michota2003surface}. Owing to these features, SERS has been widely applied in chemical sensing~\cite{SERSchem}, environmental monitoring~\cite{SERSambiente}, food safety~\cite{sersfood}, and life science research~\cite{57-masson-sers-neuro,lyu2024sers}. In most of these approaches,  the amplification of Raman scattering is obtained using nanostructured planar substrate where the analyte is deposited. 
Transferring SERS approaches from standard plane substrates to optical fiber probes would further extend the range of applications as the small footprint, versatility, and biocompatibility of optical fibers would allow remote light delivery and signal collection through minimally invasive access in scenarios where conventional free-space optics cannot operate~\cite{56-sers-fiber,22dannifibra,24-endoscopy}.

Optical fiber SERS probes, therefore, have been investigated as compact biosensors, providing molecular fingerprints directly at the site of interest~\cite{-prev1-gao2025emerging,p-rev2}. The performance of such probes critically depends on how the plasmonic nanostructures are integrated on the fiber. To this end, the several strategies developed to nanostructure fiber tips can be grouped in two main families: top-down and bottom-up approaches~\cite{SERS-tvsb}. Top-down methods offer fine and reproducible control over the nanostructures geometry, using techniques such as electron-beam lithography (EBL)~\cite{lito}, ion beam lithography~\cite{30-fib}, two photon lithography~\cite{p2photonlit} or nanoimprinting~\cite{pnanoimprint}. However, these techniques are inherently serial, time-consuming, and expensive, and they are unsuited to non-planar substrates such as fiber facets, whose high aspect ratio makes the fabrication cumbersome and hardly scalable~\cite{fiber_lito}.

This bottleneck can be circumvented using bottom-up approaches, which are instead compatible with large-scale, scalable, and low-cost fabrication, at the expense of a lower control on the achievable morphology.
Examples of bottom up  strategies include self-assembly of plasmonic enhancers, either through on-site morphological reconfiguration driven by temperature gradients such as solid state dewetting~\cite{01,40spettridpoamina}, or by colloidal synthesis of nanoparticles (NPs) and subsequent integration on the fiber~\cite{55-stelline,andrade2010multilayer}. 
Nonetheless, these approaches are not free from drawbacks. Solid-state dewetting requires high temperature annealing, a process that  embrittles the fiber and is incompatible with fibers materials with relatively low melting points (e.g. borosilicate). By contrast, the chemical synthesis of colloids usually requires reducing and capping agent that remains adsorbed on the NP surface, producing a signal that might interfere with that of the analyte~\cite{citrate-background}. 
Other synthetic routes relying on surfactants or polymeric stabilizers raise biocompatibility concerns for in vivo applications~\cite{144-surfactant-citotoxicity,145-green-chemistry} and may  prevent the analyte from approaching the NP~\cite{146-accessible-surfactant}. Removing these species typically requires additional post-processing steps~\cite{sebastianella2026organic}.

Overall, we still lack versatile and practical approaches for scalable nanostructuring of SERS fiber probes that offer high optical performances without the technical limitations of top-down approaches or the chemical drawbacks of colloidal synthesis .     

In this work, we address these limitations by introducing a novel, scalable approach to fabricate efficient fiber-SERS probes incorporating large-area, randomly distributed plasmonic nanostructures assembled from colloidal gold NPs produced via atmospheric plasma synthesis without chemical reducing nor capping agents~\cite{02plasma,n_nam2025pH,plasma-NPs-SERS,lin2022microfluidic}. In the following, we characterize the NPs synthesis and we describe the fabrication process. We then analyze the effect of the described method on the field enhancement produced on the fiber tip, using numerical simulations tailored to the actual morphology of the nanostructured tip. Lastly, we validate through-fiber SERS detection of molecular analytes that reach a limit of detection (LOD) challenging the state of the art.  These results make us envision that our approach can represent a promising strategy towards innovative nano-optical probes for in-situ SERS sensing.

\section{Results and discussion}

\subsection{Plasma-driven synthesis and characterization of Au NPs  }
\begin{figure*}[hbt]
    \centering
    \includegraphics[width=1\linewidth, trim=0 11cm 0 0, clip]{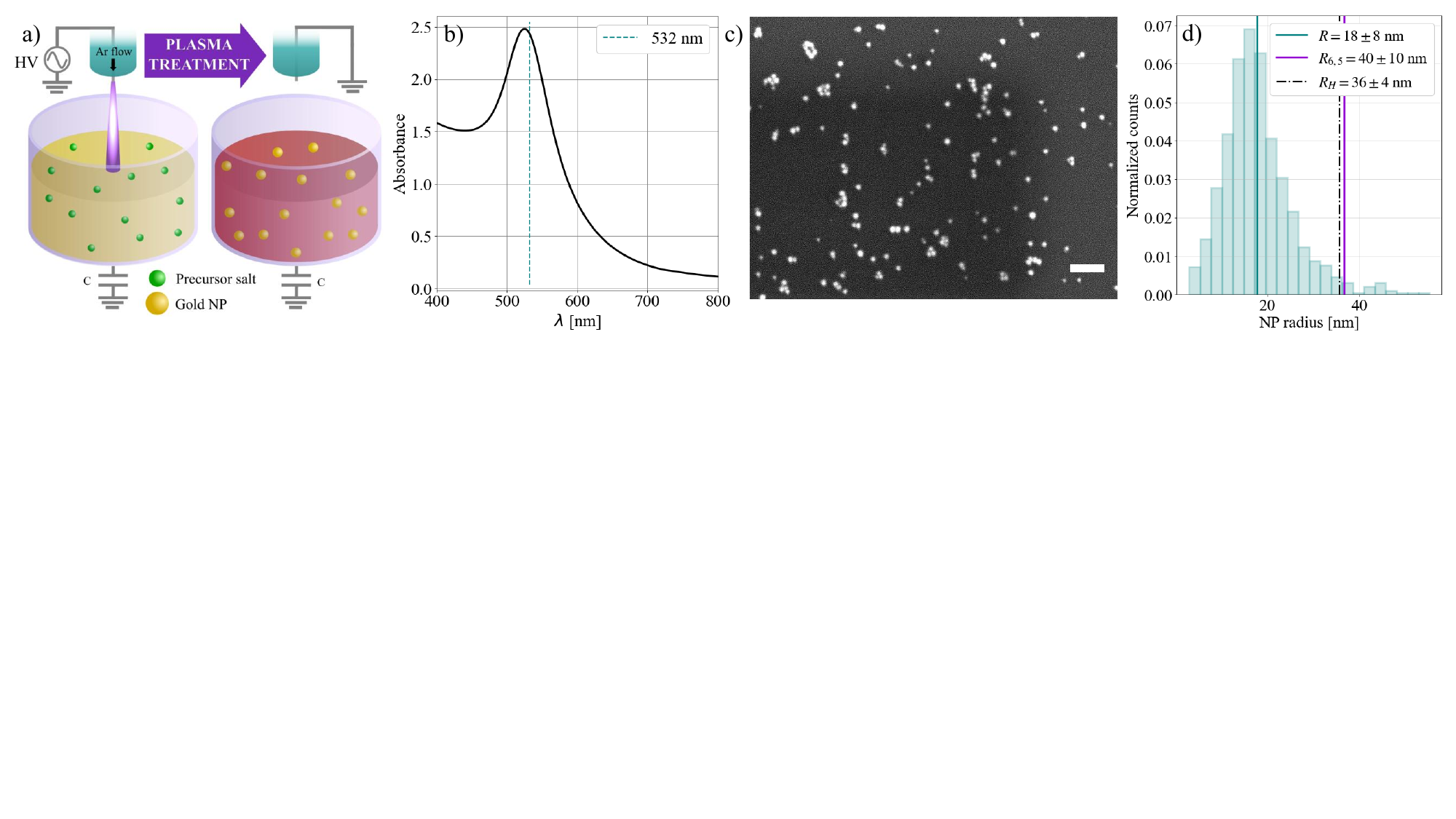}
    \caption{(a) Illustration of the plasma synthesis: the plasma jet, sustained by Argon flow and high voltage, converts the precursor salt into gold NPs. The beaker is on a plate connected to a grounded capacitor. (b) Absorbance spectrum of the colloidal NPs showing a surface plasmon resonance peak matched to the 532 nm excitation wavelength. (c) Scanning electron microscopy (SEM) image of the NPs on a silicon substrate (scale bar: 200 nm). (d) Distribution of area-equivalent NP radii obtained from the SEM image. The number weighted average of the distribution $R$, obtained with SEM imaging, is compared to the intensity-weighted average $R_{\text{6,5}}$ and to the hydrodynamic radius $R_H$ obtained via DLS measurement.}
    \label{fig1}
\end{figure*}

Atmospheric plasma synthesis has recently emerged as an alternative route for plasmonic NPs production, offering a viable alternative to traditional methods based on citrate reduction\cite{xuan2022synthesis}.  However, the fabrication of nano-optical fiber probes using plasma-synthetised NPs has not been reported yet. Therefore, we investigated the morphological and optical properties of plasma NPs to assess their suitability for fiber-optic based SERS sensing at visible excitation wavelengths.

The NP synthesis relied on a high-voltage plasma jet (10 kV at 17 kHz), working at room temperature and atmospheric pressure to reduce a precursor salt AuCl$_4$H$_7$O$_3$, favoring the nucleation of free gold atoms and the  subsequent formation of NPs (Figure \ref{fig1}a, see Methods Section  \ref{methods:synthesis})~\cite{02plasma,n_nam2025pH}.
Notably, this approach did not introduce chemical reducing agents as citrate, that may create spurious Raman signals~\cite{plasma-NPs-SERS}, nor surfactants, that may prevent the analyte attachment~\cite{146-accessible-surfactant}. \\

To identify the best fabrication conditions, we screened different synthesis recipes using basic or neutral precursor solution and treatment with argon or in air (Supplementary Information). Among the tested batches, the NPs synthesized with an Ar-sustained plasma in a basic solution showed the most intense resonance and no significant aggregation (Figure S1a,d). By comparison, a neutral solution drastically reduced the amplitude of the resonance (Table S2, Figure S1b), while the treatment in air induced significant aggregation (Figure S1c). The absence of surfactant challenged NP stability, so we monitored aggregations in the colloidal solution via DLS and after the attachment process via SEM imaging. 

Thus we chose for SERS through fiber the NPs produced with an Ar-sustained plasma in a basic solution, showing a surface plasmon resonance peak  at 525~nm, as measured through a spectrophotometer (see Figure~\ref{fig1}b and Methods Section \ref{MethodsUV}). 
This choice was also convenient because the Raman peaks of interest lied in the fingerprint range [1200~cm$^{-1}$, 1800~cm$^{-1}$], corresponding to [568~nm, 588~nm] for a 532~nm excitation, which fell on the descending branch of the absorbance peak~\cite{135-van}.

We estimated the size of the NPs deposited on a silicon substrate using Scanning Electron Microscopy (SEM) imaging (Figure \ref{fig1}c and S1a). By calculating an equivalent radius from the area within the NP contour for each particle, we obtained an average radius $R=18\pm8$~nm (average $\pm$ standard deviation), as shown in Figure~\ref{fig1}d (see Methods Section \ref{MethodsUV}).
A further estimate of the NP size was obtained from Dynamic Light Scattering (DLS) measurements in solution. A stretched exponential fit of the autocorrelation function (Figure S1e) yielded a hydrodynamic radius $R_H=36\pm4$~nm (average and standard deviation, see Supplementary Information, table S3 and Methods Section~\ref{DLS_methods}). 
We obtained a stretching exponent $\beta=0.70\pm0.02$ significantly lower than 1, indicating the presence of some aggregates and polydispersity of the sample~\cite{stretchedexp1,stretchedexp2}. 
To compare the particle size obtained from the two different techniques, we estimated the intensity-weighted mean particle radius~\cite{hassan2015making} from SEM images, obtaining $R_{\text{6,5}}=40\pm10$ nm (see Methods section \ref{MethodsUV}).  
A compatibility test between $R_{\text{6,5}}$ and $R_H$ confirmed that the hypothesis of equal radii cannot be rejected at the 5\% significance level ($\rho = 0.09$, corresponding to $p = 0.93$, see Methods Section). 
Therefore, the size analysis, validated across the two methods, revealed that the sample was not strictly monodisperse with aggregates already present before deposition. We observed that while aggregates and closely spaced NPs could generate additional plasmonic hot spots in the gaps between particles~\cite{wang2019shell}, the dispersion in size and the irregular aggregation could make the enhancement spatially heterogeneous.

Lastly, we measured the NP charge via Z potential measurement, finding that the NPs had a negative potential of  $\zeta=-32 \pm 5$ mV (average $\pm  $ standard deviation, table S1, see Methods Section \ref{MethodsUV}). This negative potential ensured a repulsive force among NPs that prevented excessive aggregation. At the same time, it offered an opportunity for electrostatic bonding of NPs to the optically-active fiber facet. 

\subsection{Nanostructured optical fibers}
\begin{figure*}[!t]
    \centering
    \includegraphics[width=0.95\linewidth,trim=0 0.5cm 1cm 0, clip]{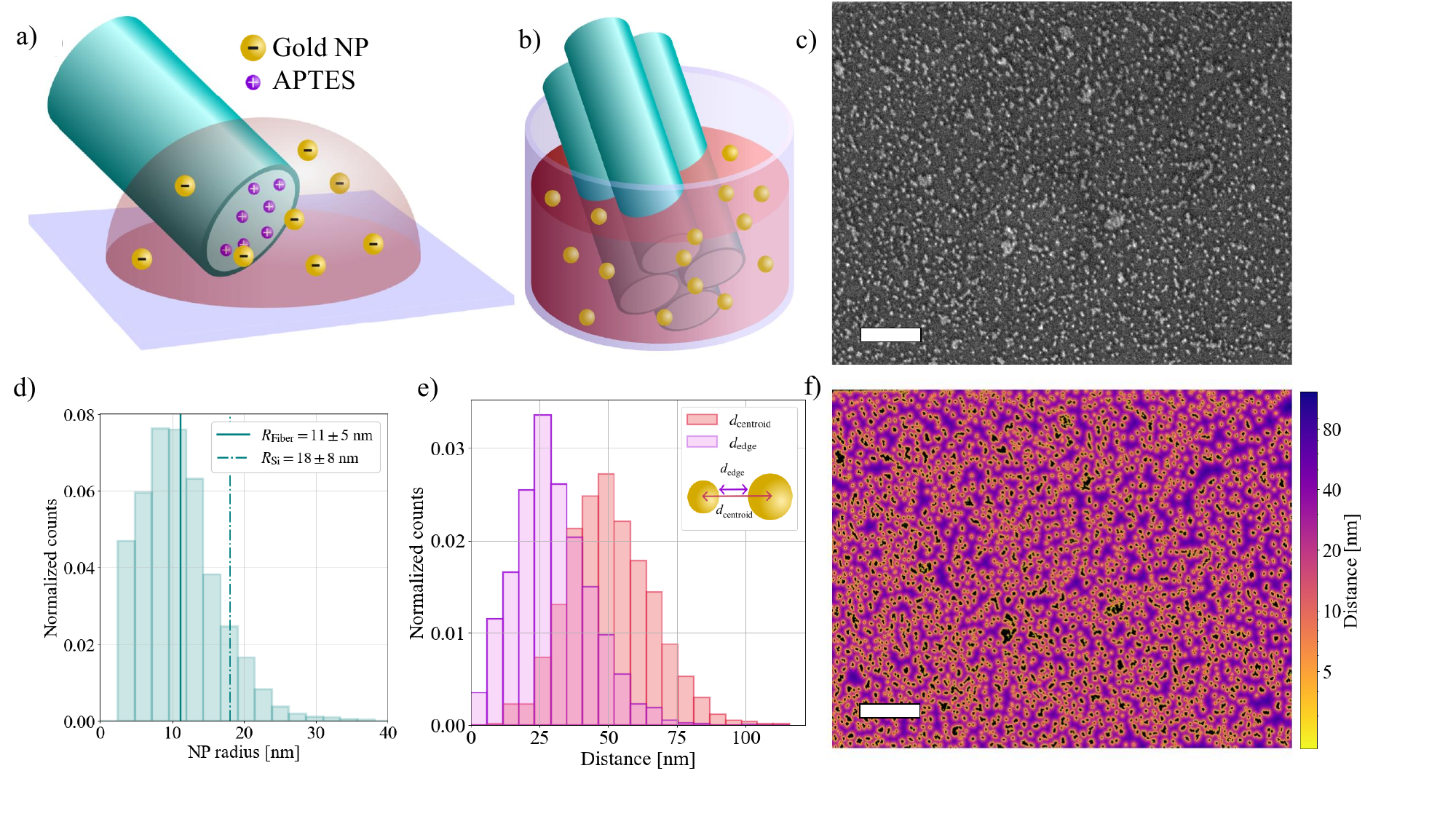}
\caption{(a) Schematic illustration of the NP attachment via electrostatic interaction between negatively charged NPs and positively charged APTES molecules on the fiber tip.
 (b) Schematic representation of the method scalability, showing the simultaneous treatment of multiple fibers in the same NP solution.
 (c) SEM image of the nanostructure on the fiber facet.
 (d) NP radius distribution derived from the SEM image of the fiber facet ($R_{\mathrm{Fiber}}$), compared with the radius of NPs deposited on a silicon substrate ($R_{\mathrm{Si}}$).
 (e) Distributions of the nearest-neighbor centroid-to-centroid and edge-to-edge distances. The resulting means and standard deviations were $d_{\mathrm{centroid}} = 50 \pm 20$~nm and $d_{\mathrm{edge}} = 30 \pm 10$~nm.
 (f) Distance map of the nanostructured fiber facet, in which each pixel was color-coded by its distance from the nearest NP edge, from yellow (closest) to violet (farthest). Scale bars 500 nm.}
\label{fig2}
\end{figure*}
We exploited the negative charge of the NPs to attach them to the fiber facet through electrostatic binding. We first cleaned and activated the fiber facet with an acid piranha solution and then we functionalized it with APTES (3-Aminopropyltriethoxysilane), whose amine groups provide a positive charge on the facet that attracted the negatively charged NPs (Figure~\ref{fig2}a, see Methods  \ref{methods:aptes}). Then, we immersed the fibers in acetic acid and rinsed them with ethanol to remove the excess APTES from the surface and avoid the formation of  a multilayer~\cite{aptes20223}. Finally, we immersed the fibers in the colloidal NP solution to attach the particles to the functionalized portions of the fiber. 
We highlight that each of the above steps could be carried out simultaneously on an entire batch of fibers in the same solutions (Figure~\ref{fig2}b), making the method scalable and with high throughput.

The obtained morphology of the nanostructured fiber tip is shown in Figure \ref{fig2}c. A size analysis revealed that effective radius of the NPs attached to the fiber was $R=11\pm5$ nm (average $\pm$ standard deviation), with the size distribution shown in fig. \ref{fig2}d (see Methods Section). Comparing against the effective radius observed with the NPs on the fiber and on the silicon wafer, we concluded that the two measurements were compatible ($\rho = 0.74$, $p \approx 0.46$), meaning that the attachment procedure didn't induce further aggregation.

Importantly, SERS performances depended not only on the NP size but also on the overall coverage and the spatial arrangement, since the enhancement could arise both from the localized surface plasmon resonance of a single NP~\cite{06plasmonics, michieli2020optimal} and from the gaps between close NPs~\cite{gaps}. 
We observed that the NPs population covered $9 \pm 2\%$ of the silica fiber surface (mean $\pm$ standard deviation, see Section S1). 
The coverage is higher than the one obtained on the silicon substrate because of the presence of APTES that promotes binding, but the formation of a more compact monolayer is likely limited by the electrostatic repulsion between the negatively charged NPs. However, we remark that the coverage we obtained is consistent with previous reports of self-assembled nanostructures, for which values below 7\%~\cite{7pc-cover} and between 7\% and 15\%~\cite{dos2024localized} have been reported.
To take into account the NPs relative spacing, we characterized the distribution of particles positions and interparticle distances by identifying the nearest-neighbor pairs and we estimated their centroid-to-centroid distance $d_{\mathrm{centroid}} = 50 \pm20$~nm (mean $\pm$ standard deviation, see Figure ~\ref{fig2}e and Methods \ref{MethodsUV}). The edge-to-edge distance $d_{\mathrm{edge}} = 30 \pm 10$~nm was obtained by subtracting the effective radii of the two NPs of each pair from the centroid-to-centroid distance.  

Since the NPs had a radius of about 11~nm, the average gap is more than twice the NP radius. We therefore expected the enhancement to be dominated by the localized plasmon resonance of single NPs, with a secondary contribution from the gaps between the largest and closest pairs\cite{jain2007universal}.
The distance map in Figure~\ref{fig2}f helps visualizing the regions where the enhancement is most likely to occur: each point of the silica fiber substrate is color-coded by its distance from the closest NP edge, with the closest points in yellow and the farthest in violet. The corresponding histogram (Figure S1f) shows that a molecule randomly adsorbed on the facet has a probability of about 9\% of lying on silica within 5~nm of the closest NP, while the probability of landing directly on a NP is $9 \pm 2\%$, equal to the surface coverage. 

Building on this characterization, we quantified how the collective enhancement depends on the radius and distances of NPs using simulated dimers with sizes and gap distances drawn from the experimental distributions, as described in Section~\ref{section:sim}.

\subsection{Simulations} \label{section:sim}
FDTD simulations were performed to evaluate the near-field enhancement of the plasmonic structures. 
First, we simulated the extinction cross section of single NPs in water. The spectra obtained at different particle radii were weighted for the experimental size distribution histogram, producing a modelled spectral response that matched the experimental measurements (Figure S2a).  

To assess whether the global enhancement on the fiber tip was dominated by individual NPs resonances or by the interaction between neighboring NPs, we modelled the response of NPs dimers on a fused silica substrate depending on the relative dimensions and distances. To do this, we considered the nearest-neighbor pairs obtained in the previous section, and characterized each pair by the minimum radius $R_{min}$, the maximum radius $R_{max}$ and the interparticle distance $d_{edge}$. First, we simulated isolated NPs on substrate. Then, we simulated the configurations of symmetric (S) dimers as well as a representative set of asymmetric dimers varying both R and $d_{edge}$ according to the experimental values (see Supplementary Information). For each configuration, the maximum intensity enhancement in the region among the two NPs was computed and organized in $d_{edge}$-R maps (Figure \ref{figSim}a,b see Supplementary Information).
To assess the relative contribution of interacting and non-interacting dimers on the overall enhancement, we identified dimer configurations ($d_{\mathrm{edge}}$ and $R$) for which the dimer's enhancement exceeds that of an isolated NP by more than $20\%$ (see Supplementary Information). We define the dimers as \textit{interacting} ($I$) if above this threshold and (\textit{non-interacting particle}, $\bar I$) otherwise. 
We found that the configurations ($d_{\mathrm{edge}}$ and  $R$) leading to interaction in symmetric dimers, also lead to interaction in asymmetric dimers if by R we consider the mean of the two NPs' radii (Fig. S2c).
Applying this segmentation to all experimentally observed dimer configurations, we found that about 42$\%$ of the dimers contribute to the field enhancement as interacting pairs. We defined as symmetric (S) the dimers where $R_{min} > 0.8\,R_{max}$ and as asymmetric ($\bar S$) the other occurrences (Figure \ref{figSim}c). Overall, the population of dimers mostly consist of asymmetric, non interacting dimers ($\bar S\bar I$, $\sim$ 60$\%$), followed by and symmetric and non interacting dimers ($S \bar I$, $\sim$ 20$\%$), asymmetric and interacting dimers ($\bar S I$, $\sim$ 16$\%$), and symmetric and interacting ($SI$, $\sim$ 5$\%$) (Figure S2d). Using this information, we then reconstructed the overall intensity enhancement distribution from the experimental data. Each experimental dimer was assigned the theoretical field enhancement of the simulated case matching its geometry and interaction regime (see Supplementary Information). As shown in (Figure \ref{figSim}c), we observe a median of the intensity enhancement distribution of about 19 and a mean of 24. As the SERS signal scales with $|E|^4/|E_0|^4$ we expect an overall enhancement in the order of $\sim10^2$.

\begin{figure*}[ht]
    \centering
    \includegraphics[width=1\linewidth, trim=0 8cm 10cm 0cm, clip]{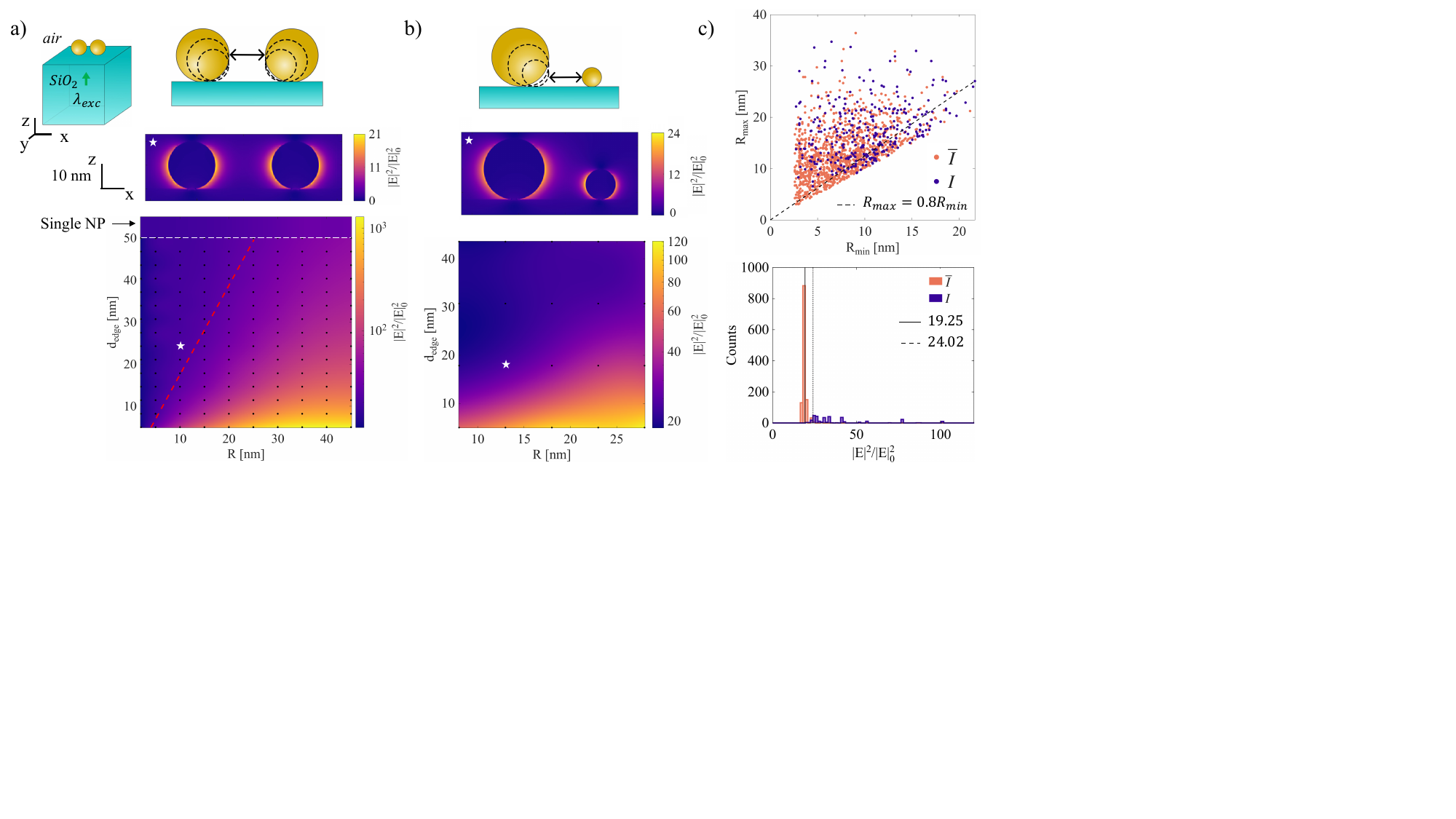}
    \caption{ a) Sketch of the simulated system in the case of symmetric dimers (not in scale), together with the field intensity enhancement distribution in the case R=10 nm, $d_{edge}$=24 nm, a configuration near to the mean radius and mean interparticle distance values represented in Figure \ref{fig2}d,e. Below, the field intensity enhancement map is represented, with black dots for the simulated configuration, whose intensity enhancement values were interpolated in 2D for better visualization. The first row of the map, separated by the dashed white line, represents the corresponding values obtained in isolated particle configuration. The red dashed line represents the $d_{edge}$-R relation for interaction to occur. b) Same as a), reporting the field intensity enhancement distribution in the asymmetric case $R_{min}$=6 nm, $R_{max}$=13 nm, $d_{edge}$=18 nm. Below, a field intensity enhancement map obtained keeping $R_{min}$ fixed at 6 nm, while changing $R_{max}$ and $d_{edge}$ values. c) Experimental data projected in the ($R_{min},R_{max}$) plane, classified by interparticle interaction ($I$ and $\bar I$). Below, the overlaid distributions of the intensity enhancement obtained in the two groups (solid/dashed line: median/mean of the combined distribution.}
    \label{figSim}
\end{figure*}

\subsection{SERS measurements}

    \begin{figure*}[ht]
    \centerline{\includegraphics[width=0.9\linewidth, trim=0 8cm 0 0, clip]{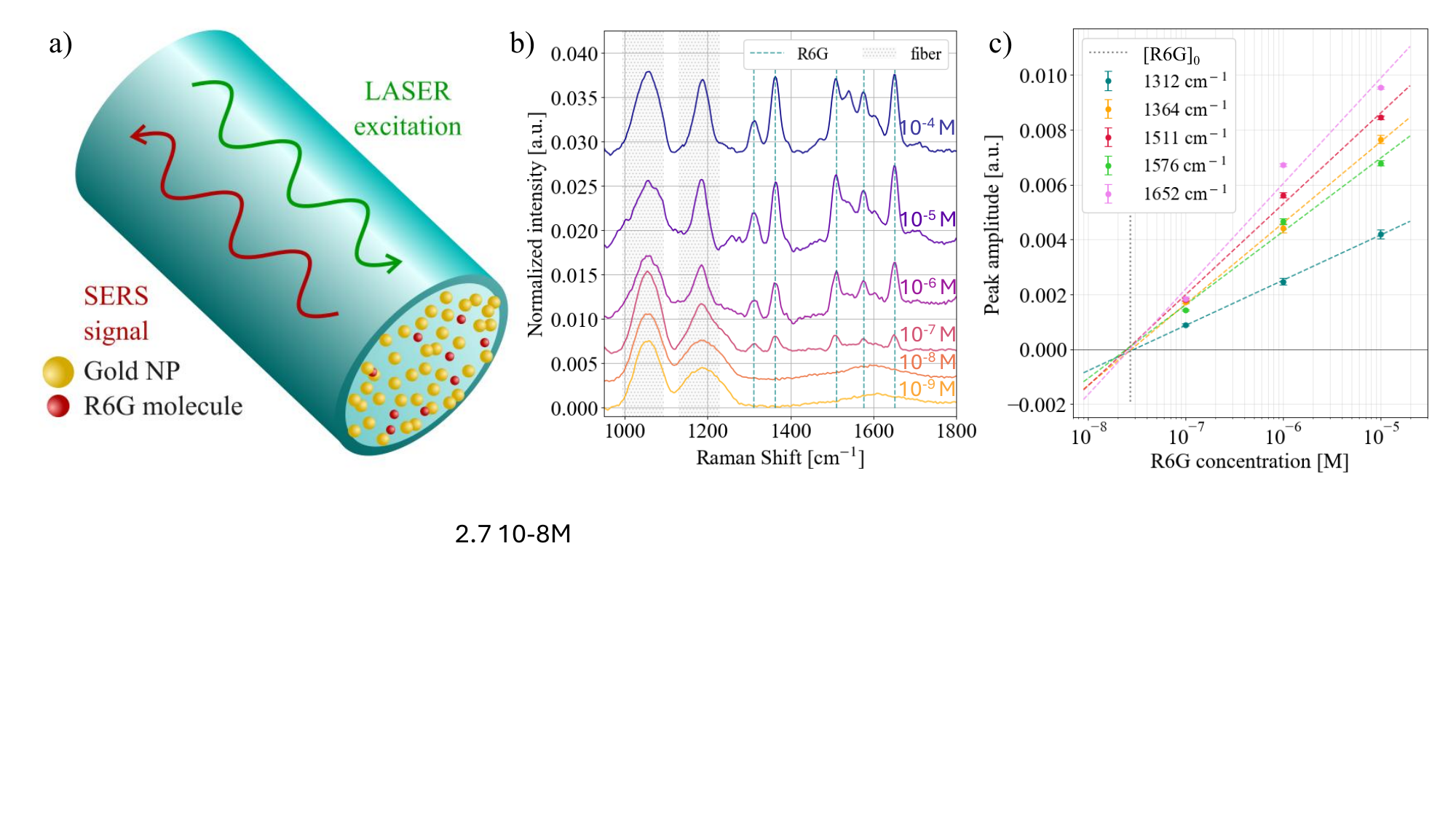}}
    \caption{a) Schematic illustration of SERS through nanostructured optical fiber on R6G molecules. Both the excitation laser and the SERS signal pass through the multi-mode optical fiber. b) SERS spectra of R6G acquired using the nanostructured optical fiber and R6G concentrations ranging from $10^{-4}$ \textsc{m} to $10^{-9}$ \textsc{m}, showing the characteristic R6G Raman peaks emerging at $10^{-7}$ \textsc{m} and above in turquoise and the fiber peaks masked in gray. c) Linear dependence of the R6G peak intensities on the concentration in the $10^{-7}$\textsc{m} to $10^{-5}$ \textsc{m} range. }
    \label{figSERS}
\end{figure*}

We used the nanostructured optical fiber to perform SERS measurements on R6G, with both the excitation laser and the SERS signal guided through the multi-mode fiber (Figure~\ref{figSERS}a, see Methods \ref{methods:sers}). The Raman fingerprint of R6G, with its characteristic peaks at 1312, 1364, 1511, 1576 and 1652~cm$^{-1}$~\cite{10-8liu2019simple}, was detectable down to a concentration of $10^{-7}$~\textsc{m} (Figure~\ref{figSERS}b).
This performance compares with previous approaches of SERS through fiber on R6G that resulted in a LOD of $1\cdot10^{-7}$ \textsc{m} for tapered fiber with double-dewetted Au nanoislands~\cite{01} and for flat fibers with surface-overstructured Au nanoislands\cite{40spettridpoamina}. These results support the conclusion that our nanostructure fibers performances are compatible with the state of the art.

For comparison, plane substrates with a compact film of naked NPs synthesized by atmospheric pressure plasma jets show a LOD of $1\cdot10^{-8}$ \textsc{m}\cite{lin2022microfluidic}.
To further investigate the limit of detection, we explored the concentration of R6G at which we expect null intensity of the Raman peaks, defined as [R6G]$_0$. We measured the intensity of these characteristic peaks as a function of concentration and we observed a linear dependence on the logarithm of the concentration between $10^{-7}$~\textsc{m} and $10^{-5}$~\textsc{m} (Figure~\ref{figSERS}c and Table S4)\cite{lod0,lod0-2}.  To find [R6G]$_0$, we fitted the lines projecting the intersection with the x axis. The estimation from the five peaks converges at [R6G]$_0$=$(2.7\pm0.2) \cdot 10^{-8}$ \textsc{m} (mean $\pm$ standard deviation). 
Although calculating an enhancement factor is challenging due to the low visibility of spontaneous Raman bands of R6G at green excitation, we observed that scaling the measured SERS counts  by a factor $\sim  50$ brings the expected signal for all peaks across all measured concentrations below the detection level (defined as 3 times the standard deviation of a silent region). Our limit of detection in the range of $0.1 \mu M$ is, therefore, broadly consistent with the numerical estimation of an overall SERS enhancement in the range of $|E|^4/|E_0|^4\sim10^2 $, when considering both the excitation and scattering terms \cite{13SERSfiber}. 

\section{Conclusions}
This work introduced nanostructured optical fiber SERS probes based on the integration of plasma-synthesized gold NPs onto the fiber. 
From a fabrication standpoint, the NPs were produced by an argon plasma operating at room temperature and atmospheric pressure, without chemical reducing agents or surfactants. The negative charge of their naked surface enabled scalable self-assembly via electrostatic interaction with the fiber facet, where a positive charge was induced by APTES functionalization.
From a functional standpoint, the surface plasmon resonance of the NPs matches to the 532~nm excitation wavelength, resonant with R6G, ensuring efficient SERS enhancement to produce a limit of detection of $10^{-7}$~\textsc{m}, in line with the state of the art~\cite{01,106lod}. 

As expected, the absence of surfactants made NPs aggregation more likely during the synthesis, as confirmed by SEM and DLS analysis. However, we did not notice additional aggregation after the attachment of the NPs on the fiber. As a result, the spacing between NPs was governed by electrostatic repulsion rather than by the presence of a surfactant. This, in turn, produced an hybrid configuration of NPs dimers where about 21\% of the NPs pairs produced an interaction hotspot. The average field enhancement ($E/E_0$) in the interacting hotspots was about 50\% higher than the average field enhancement of non interacting NPs. While our analysis was limited to considering the maximum value of enhancement in nearest neighbors, therefore not considering the field enhancement integral over many-particle assemblies, we believe that this configuration opens the opportunity for optimizing the overall enhancement, understanding the role that gap distance and NPs size play in the interparticle interaction. \\
This, combined with scalability and effectiveness of our approach, let us envision that it provides a novel, promising complement to the expanding field of optical fiber SERS probes for label-free optical spectroscopy in remote environments.

\section{Methods}
\subsection{Plasma treatment for NPs synthesis}\label{methods:synthesis}
We synthesized gold NPs via plasma-induced nucleation in a 0.7 mmol/L precursor solution of gold(III) chloride trihydrate AuCl$_4$H$_7$O$_3$ (11 mg) in deionized water (\SI{40}{\milli \liter}).
The pH of the solution was adjusted using sodium hydroxide (NaOH). The  PH measurement was performed using the  XS PC 80 PRO Stirrer - Bench multi-parameter.\\
An atmospheric pressure plasma jet was employed to synthesize the gold NPs inside the liquid solution with the needle-to-liquid configuration. As indicated in Figure \ref{fig1}a, a \SI{12}{\milli\liter} gold precursor solution was placed in a plexiglass container, positioned between a needle and plate electrodes. The needle served as a power electrode, connected to a AC high-voltage power supply with voltage of 10 kV and the frequency of 17 kHz. Instead, the plate served as a ground electrode located beneath the container connected to the ground through the a 2200 pF capacitor. The distance between the power electrode and liquid surface was fixed at 2 mm. Argon gas with a flow rate of 0.09 standard liters per minute was inserted from inside the needle as working gas. The solution was treated for 5 min while simultaneously stirred with a magnetic stirrer. At the end of the treatment the solution turned color from transparent to red. 
We placed a drop of NPs solution on a silicon wafer for morphological characterizations, after cleaning by sonication in ethanol and deionized water for 5 min each.

\subsection{NPs characterization}
\textit{Optical characterization via spectrophotometer}\\\label{MethodsUV}
To characterize the optical response of the plasma-synthesized NPs, we used a Jasco V-670 spectrophotometer. We acquired the absorption spectra of the colloidal solutions in a quartz cuvette (1~cm optical path) over the 400-800~nm range, at a scan speed of 400~nm/min with a data pitch of 2~nm. We applied the dark correction, obtained acquiring with the light source turned off, and the bright correction, acquired without the sample.\\\\
\textit{Scanning electron microscopy (SEM) imaging}\\
We characterized NPs morphology through SEM imaging (Zeiss Sigma HD and Tescan Solaris). We coated nanostructured fibers with a 1 nm thick Cr layer prior to imaging.\\ 
We processed the SEM images by adjusting brightness and contrast and using Gaussian smoothing or despeckle filters. In Figure S1C we also created a background image with a gaussian filter ($\sigma$=10 pixel) and we took the ratio between the original image and the background. After preprocessing, we applied intensity thresholding to delineate the NP contours and we calculated the equivalent NP radius as  $R_i=\sqrt{\frac{A_i}{\pi}}$, where $A_i$ represented the area enclosed by the NP contour. For the NPs deposited on a silicon wafer (Figure S1a), we excluded aggregates with $R_i \geq 70$~nm (exceeding the mean by more than $6\sigma$) identifying them as aggregated during the deposition process. In the case of NPs on fiber (Figure \ref{fig2}c), the threshold was $R_i\geq40$ nm (more than 5$\sigma$ above the average).\\
The average radius $R=\sum_i R_i /N$ is the number-weighted mean of the NP radii measured from SEM images. To compare the SEM particle size with the hydrodynamic radius obtained from DLS, we also computed the intensity-weighted mean particle radius~\cite{hassan2015making}
\begin{equation}\label{R65}
R_{\mathrm{6,5}} = \frac{\sum_i R_i^6}{\sum_i R_i^5},
\end{equation}
where $R_i$ are the NP radii measured from SEM images. The compatibility between pairs of measurements $x_1$ and $x_2$, with uncertainties $\sigma_1$ and $\sigma_2$, was evaluated through the coefficient $\rho=\frac{|x_1-x_2|}{\sqrt{\sigma_1^2+\sigma_2^2}}$.\\\label{sec:compatibility}\\
We identified nearest-neighbors (n.n.) pairs based on the NP centroids and calculated the n.n. distance both as the center-to-center distance and as the edge-to-edge distance, we obtained the latter by subtracting the equivalent radius of the n.n. NPs to the centroid distance. \\\\

\textit{Dynamic Light Scattering (DLS) and Z potential}\\
We performed DLS and Z potential measurements on the colloidal NP solution diluted 1:50 (\SI{100}{\micro\liter} of solution in \SI{5}{\milli\liter} of milliQ water) using a Zetasizer Nano-ZS (Malvern Instruments, Worcestershire, UK). The Z potential measurement, which lasted 1 minute at an applied voltage of \SI{150}{\milli\volt}, was repeated 3 times. The DLS measurement was performed with a laser wavelength $\lambda = 633$ nm at a fixed scattering angle $\theta = 173^{\circ}$ and repeated 4 times.\\
We estimated the hydrodynamic radius $R_H$ from the DLS measurements by fitting the intensity autocorrelation function with a stretched exponential decay:\begin{equation}
    g_2(t) - 1 = A\, e^{-\big(\frac{2t}{\tau}\big)^{\beta}}+B,
\end{equation}
where $A$ is the coherence factor (intercept at $t=0$), B the baseline, $\tau$  the relaxation time, and $\beta$ the stretching exponent. 
After correcting the value of $\tau$ extracted from the fit for the stretching exponent, $\tau_m = \dfrac{\tau}{\beta} \Gamma\Big(\dfrac{1}{\beta}\Big)$, we estimated the diffusion coefficient from the average relaxation time $\tau_m$ via 
\begin{equation}
    D_0 = \frac{1}{\tau_m q^2}, \qquad q = \frac{4\pi n}{\lambda}\sin\!\left(\frac{\theta}{2}\right),
\end{equation}
where $n = 1.33$ is the refractive index of water.
Finally, we obtained the hydrodynamic radius from the Stokes-Einstein relation: \label{DLS_methods}
\begin{equation}
    R_H = \frac{k_B T}{6\pi \eta D_0 },
\end{equation}
with $k_B$ the Boltzmann constant, $T=25~^\circ\mathrm{C}$ the sample temperature, and $\eta=0.89\cdot10^{-3}$ Pa s the solvent viscosity.

\subsection{Nanostructured optical fibers}\label{methods:aptes}
We applied a connectorization procedure to each optical fiber to facilitate handling and enable coupling with external optical devices. The silica optical fibers featured a numerical aperture $\text{NA} = 0.22$, a \SI{200}{\micro\meter} core, and a \SI{20}{\micro\meter} cladding. We removed protective buffer jackets by immersing the fiber in acetone for 10 minutes. We cleaved one end of the fiber using a manual fiber cleaver with a $0.5^\circ$ tolerance. We inserted the opposite end into a ferrule and secured using a bi-component epoxy adhesive. Following curing, we scored the protruding fiber stub at the ferrule face using a ruby scribe equipped with a $30^\circ$ single-bevel blade and we mechanically polished it using sequential lapping sheets with decreasing grain sizes from \SI{3}{\micro\meter} to \SI{0.3}{\micro\meter}. We performed polishing on a flat glass substrate with the ferrule secured in a dedicated polishing puck. The quality of the end-faces was verified via emission and transmission inspection using a fiber microscope.\\
We subsequently immobilized NPs onto the fiber tip via APTES functionalization~\cite{aptes20223,Aptes1miranda2020facile}. We cleaned the fiber tip by immersion in an acid piranha solution for 10 minutes, followed by a 1:10 v/v solution of (3-aminopropyl)triethoxysilane (APTES) in ethanol for 20 minutes. To promote a uniform monolayer, we then immersed the fibers in an acetic acid-ethanol solution (6:100 v/v) for 20 minutes. After rinsing with ethanol, we immersed the functionalized tips in the NPs colloidal solution for 10 minutes to complete the assembly.

\subsection{Simulations}
3D Finite-Difference Time-Domain (FDTD) simulations were performed to study the optical response of the nanostructures (Ansys Lumerical FDTD 2025 R2.4). 
We modeled NPs as nanospheres with a radius spanning from 2 to 50 nm, using the total-field scattered-field (TFSF) technique to illuminate the particle with a linearly polarized (x-axis) plane wave spanning the visible spectrum ($\lambda = 400\text{-}600\text{ nm}$). A localized sub-nanometer mesh override region was applied around the simulated nanostructure, down to a minimum of 0.05 nm in presence of small radii or $d_{edge}$ values. PML absorbing boundaries were used, while taking advantage of the symmetry of the system using symmetric and antisymmetric conditions in y and x directions. The refractive index data for gold was taken from Johnson and Christy database~\cite{johnson1972optical}, while for silica we referred to Palik's Handbook~\cite{palik1985handbook}. \\
To study the interactions occurring in the case of dimers on silica substrate, NPs couples were simulated with the different radius values, changing $d_{edge}$ between 5 and 45 nm. In this case, the TSFS source was set at 532 nm. Both symmetric and asymmetric dimers were simulated, as well as single particles on substrate (Figure \ref{figSim}, see Supplementary Information). The field intensity enhancement was calculated as the maximum value of the field intensity in the region among the two NPs, normalized to the maximum value of the field intensity in absence of the plasmonic nanostructure ($|E|^2/|E_0|^2$, see Supplementary Information).

\subsection{SERS measurements }\label{methods:sers}
Through fiber SERS spectra were acquired using a confocal Raman system (Horiba XploRATM PLUS) with circularly polarized, 532 nm excitation at 18 mW. Solutions  of R6G (Rhodamine 6G,  Sigma Aldrich) were prepared in concentration  $10^{-4}$ \textsc{m} to $10^{-9}$ \textsc{m}).  

We immersed the nanostructured fiber tips in drops of R6G at increasing concentrations for 20 minutes, rinsed them with deionized water to remove excess solution, and placed the fiber under the microscope, with the nanostructured tip a the distal end from the objective. At R6G concentrations of $10^{-4}$ \textsc{m}, strong fluorescence produced an intense linear background that could saturate the detector. We photobleached the fiber before acquisition by irradiating it at 50\% laser intensity.\\
We processed the spectra by subtracting an asymmetric least squares baseline, setting the smoothness of the baseline at $\lambda=10^3$ as the second-derivative penalty, $p=0.001$ as the weight assigned to positive residuals, and $\mathrm{n_{iter}}=4$ iterations, sufficient for convergence. We normalized the spectrum integral in the region [\SI{1000}{\per\centi\meter}, \SI{1250}{\per\centi\meter}], where the signal mainly arises from the silica peaks, which were independent of the R6G concentration. Finally, we applied a mild smoothing with a Savitzky--Golay filter (window of 5 points, second-order polynomial), shifting the spectra vertically for visualization purposes.

\section*{A\lowercase{uthor Contributions}}

A.R. and E.S. developed the NPs synthesis and characterization and fabricated the fibers. A.R., C. G. and G.C. developed and performed the fiber based measurements. C.Z. developed the numerical models. C.L. and R.F. performed the DLS and Z-potential measurements. A.R. and C.Z. analyzed the data. A.R and C.Z. drafted the manuscript and prepared the figures. All authors edited the manuscript. B. K., A.P. and F.P. jointly supervised the project. 

\section*{A\lowercase{cknowledgments} }
This research is funded by the European Union (ERC, NEUROLIDAR, 101163003). Views and opinions expressed are however those of the author(s) only and do not necessarily reflect those of the European Union or the European Research Council. Neither the European Union nor the granting authority can be held responsible for them.
\section*{C\lowercase{onflicts of Interest}}
The authors declare no conflicts of interest. 
\printbibliography

@article{02plasma,
  author       = {Habib, T. and Ceroni, L. and Patelli, A. and Caiut, J. M. A. and Caillier, B.},
  title        = {Impact of micropulse and radio frequency coupling in an atmospheric pressure plasma jet on the synthesis of gold nanoparticles},
  journal      = {Plasma},
  year         = {2023},
  volume       = {6},
  number       = {4},
  pages        = {623--636},
  doi          = {10.3390/plasma6040043}
}

@article{jain2007universal,
  title={On the universal scaling behavior of the distance decay of plasmon coupling in metal nanoparticle pairs: a plasmon ruler equation},
  author={Jain, Prashant K and Huang, Wenyu and El-Sayed, Mostafa A},
  journal={Nano letters},
  volume={7},
  number={7},
  pages={2080--2088},
  year={2007},
  publisher={ACS Publications},
  doi={  10.1021/nl071008a}}

@article{01,
  author       = {Zheng, D. and Pisano, F. and Collard, L. and Balena, A. and Pisanello, M. and Spagnolo, B. and Mach‐Batlle, R. and Tantussi, F. and Carbone, L. and De Angelis, F. and Valiente, M. and Prida, L. d. L. and Ciracì, C. and De Vittorio, M. and Pisanello, F.},
  title        = {Toward Plasmonic Neural Probes: SERS Detection of Neurotransmitters through Gold Nanoislands‐decorated Tapered Optical fibers with sub‐10 nm Gaps},
  journal      = {Advanced Materials},
  year         = {2022},
  pages        = {2200902},
  doi          = {10.1002/adma.202200902}
}

@book{06plasmonics,
  editor       = {Enoch, S. and Bonod, N.},
  title        = {Plasmonics},
  year         = {2012},
  publisher    = {Springer Berlin Heidelberg},
  doi          = {10.1007/978-3-642-28079-5}
}

@phdthesis{12,
  author       = {Ioannis Papadopoulos},
  title        = {Dynamic Control of Light Transmission through Multimode Fibers},
  school       = {{École Polytechnique Fédérale de Lausanne}},
  type         = {{Thèse No 6041}},
  year         = {2014},
  address      = {Lausanne, Switzerland},
  month        = {February}
}

@article{13SERSfiber,
  title={A comprehensive numerical study on fiber optic SERS probe design},
  author={Kim, Sanggon and Gomes, Orisson Ponce and De Koninck, Yves and Messaddeq, Younes},
  journal={The Journal of Physical Chemistry C},
  volume={128},
  number={15},
  pages={6357--6369},
  year={2024},
  publisher={ACS Publications},
  doi={10.1021/acs.jpcc.3c07618}
}

@article{22dannifibra,
  title={Side-view holographic endomicroscopy via a custom-terminated multimode fibre},
  author={Silveira, Beatriz M and Pik{\'a}lek, Tom{\'a}{\v{s}} and Stiburek, Miroslav and Ondr{\'a}{\v{c}}kov{\'a}, Petra and J{\'a}kl, Petr and Leite, Ivo T and {\v{C}}i{\v{z}}m{\'a}r, Tom{\'a}{\v{s}}},
  journal={Optics express},
  volume={29},
  number={15},
  pages={23083--23095},
  year={2021},
  publisher={Optical Society of America},
  doi={10.1364/OE.426235}
}

@article{38aufe,
  title={SERS sensing of dopamine with Fe (III)-sensitized nanogaps in recleanable AuNP monolayer films},
  author={Niihori, Marika and F{\"o}ldes, Tam{\'a}s and Readman, Charlie A and Arul, Rakesh and Grys, David-Benjamin and Nijs, Bart de and Rosta, Edina and Baumberg, Jeremy J},
  journal={Small},
  volume={19},
  number={48},
  pages={2302531},
  year={2023},
  publisher={Wiley Online Library},
  doi={10.1002/smll.202302531}
}

@article{40spettridpoamina,
  title={Direct Nucleation of Hierarchical Nanostructures on Plasmonic Fiber Optics Enables Enhanced SERS Performance},
  author={Zheng, Di and Scarfiello, Riccardo and Kashif, Muhammad Fayyaz and Collard, Liam and Piscopo, Linda and Andriani, Maria Samuela and Perrone, Elisabetta and Nobile, Concetta and De Vittorio, Massimo and Pisanello, Ferruccio and others},
  journal={arXiv preprint arXiv:2503.11534},
  year={2025},
  doi={10.1002/advs.202509947}
}

@article{42sersreview,
  title={Surface-enhanced Raman spectroscopy: a half-century historical perspective},
  author={Yi, Jun and You, En-Ming and Hu, Ren and Wu, De-Yin and Liu, Guo-Kun and Yang, Zhi-Lin and Zhang, Hua and Gu, Yu and Wang, Yao-Hui and Wang, Xiang and others},
  journal={Chemical Society Reviews},
  year={2025},
  publisher={Royal Society of Chemistry},
  doi={10.1039/d4cs00883a}
}

@article{n_nam2025pH,
  title={Effect of the pH on the Formation of Gold Nanoparticles Enabled by Plasma-Driven Solution Electrochemistry},
  author={Nam, Jae Hyun and Bruggeman, Peter},
  journal={Plasma Processes and Polymers},
  volume={22},
  number={1},
  pages={2400140},
  year={2025},
  publisher={Wiley Online Library},
  doi={10.1002/ppap.202400140}
}

@article{gaps,
  title={Plasmonic nanogap-enhanced Raman scattering with nanoparticles},
  author={Nam, Jwa-Min and Oh, Jeong-Wook and Lee, Haemi and Suh, Yung Doug},
  journal={Accounts of chemical research},
  volume={49},
  number={12},
  pages={2746--2755},
  year={2016},
  publisher={ACS Publications},
  doi={10.1021/acs.accounts.6b00409}
}

@article{144-surfactant-citotoxicity,
title = {Cytotoxicity of organic surface coating agents used for nanoparticles synthesis and stability},
journal = {Toxicology in Vitro},
volume = {29},
number = {4},
pages = {762-768},
year = {2015},
issn = {0887-2333},
doi = { 10.1016/j.tiv.2015.01.017},
author = {Ying Zhang and Brandon Newton and Eybriunna Lewis and Peter P. Fu and Ramzi Kafoury and Paresh C. Ray and Hongtao Yu},

}

@article{145-green-chemistry,
  title={Green synthesis of metallic nanoparticles: a review},
  author={Kumari, S Chaitanya and Dhand, Vivek and Padma, P Naga},
  journal={Nanomaterials},
  pages={259--281},
  year={2021},
  publisher={Elsevier},
  doi={10.1016/B978-0-12-822401-4.00022-2}
}

@article{146-accessible-surfactant,
  title={SERS as a probe of surface chemistry enabled by surface-accessible plasmonic nanomaterials},
  author={Xu, Yikai and Zhang, Yingrui and Li, Chunchun and Ye, Ziwei and Bell, Steven EJ},
  journal={Accounts of Chemical Research},
  volume={56},
  number={15},
  pages={2072},
  year={2023},
  doi={10.1021/acs.accounts.3c00207}
}

@article{24-endoscopy,
  title={110 $\mu$m thin endo-microscope for deep-brain in vivo observations of neuronal connectivity, activity and blood flow dynamics},
  author={Stiburek, Miroslav and Ondr{\'a}{\v{c}}kov{\'a}, Petra and Tu{\v{c}}kov{\'a}, Tereza and Turtaev, Sergey and {\v{S}}iler, Martin and Pik{\'a}lek, Tom{\'a}{\v{s}} and J{\'a}kl, Petr and Gomes, Andr{\'e} and Krej{\v{c}}{\'\i}, Jana and Kolb{\'a}bkov{\'a}, Petra and others},
  journal={Nature Communications},
  volume={14},
  number={1},
  pages={1897},
  year={2023},
  publisher={Nature Publishing Group UK London},
  doi={10.1038/s41467-023-36889-z}
}

@article{56-sers-fiber,
  title={Surface-Enhanced Raman Scattering Optical Fiber Sensors: Advances and Prospects},
  author={Lei, Tao and Deng, Chaoyue and Yang, Xiaozhan and Feng, Wenlin},
  journal={Journal of Raman Spectroscopy},
  volume={56},
  number={12},
  pages={1444--1456},
  year={2025},
  publisher={Wiley Online Library},
  doi={10.1002/jrs.70058}
}

@article{57-masson-sers-neuro,
  title={Surface-enhanced Raman scattering nanosensing and imaging in neuroscience},
  author={Boudries, Ryma and Williams, Hannah and Paquereau--Gaboreau, Soraya and Bashir, Saba and Hojjat Jodaylami, Maryam and Chisanga, Malama and Trudeau, Louis-Eric and Masson, Jean-Francois},
  journal={ACS nano},
  volume={18},
  number={34},
  pages={22620--22647},
  year={2024},
  publisher={ACS Publications},
  doi={10.1021/acsnano.4c05200}
}

@article{SERSchem,
  title={SERS cheminformatics: opportunities for data-driven discovery and applications},
  author={Tan, Emily Xi and Nguyen, Lam Bang Thanh and Jin, Yubin and Lv, Yan and Phang, In Yee and Ling, Xing Yi},
  journal={ACS Central Science},
  volume={11},
  number={11},
  pages={2034--2052},
  year={2025},
  publisher={ACS Publications},
  doi={10.1021/acscentsci.5c00785}
}

@article{SERSambiente,
  title={Shining a light on environmental science: Recent advances in SERS technology for rapid detection of persistent toxic substances},
  author={Sun, Zhenli and Ji, Xunlong and Lu, Shaoyu and Du, Jingjing},
  journal={Journal of Environmental Sciences},
  volume={153},
  pages={251--263},
  year={2025},
  publisher={Elsevier},
  doi={10.1016/j.jes.2024.08.022}
}

@article{sersfood,
  title={Recent advances in SERS-based detection of organophosphorus pesticides in food: A critical and comprehensive review},
  author={Zheng, Kaiyi and Shang, Xianwen and Qin, Zhou and Zhang, Yang and Shi, Jiyong and Zou, Xiaobo and Zhang, Meng},
  journal={Foods},
  volume={14},
  number={21},
  pages={3683},
  year={2025},
  publisher={MDPI},
  doi={10.3390/foods14213683}
}

@article{SERS-tvsb,
  title={A surface chemistry perspective on SERS: revisiting the basics to push the field forward},
  author={Deriu, Chiara and Fabris, Laura},
  journal={Chemical Society Reviews},
  volume={54},
  number={11},
  pages={5224--5247},
  year={2025},
  publisher={The Royal Society of Chemistry},
  doi={10.1039/d4cs01242a}
}

@article{lito,
  title={Design of isolated lithographic SERS structures with enhanced sensitivity},
  author={Jin, Xin and Xia, Hui and Brueck, SRJ},
  journal={Scientific Reports},
  volume={16},
  number={1},
  pages={5350},
  year={2025},
  publisher={Nature Publishing Group UK London},
  doi={10.1038/s41598-025-31076-0}
}

@article{30-fib,
  title={Fiber Optic Biosensors Exploiting Localized Surface Plasmon Resonance from Non-Spherical Nanostructures: A Review},
  author={Moslemi, Amin and Esposito, Flavio and Campopiano, Stefania and Giordano, Michele and Sansone, Lucia and Iadicicco, Agostino},
  journal={IEEE Sensors Journal},
  year={2026},
  publisher={IEEE},
  doi={10.1109/JSEN.2026.3727701}}

@article{55-stelline,
  title={Fiber-optic sensing system using polyhedral plasmonic nanostructures as SERS-active substrates},
  author={Le, Thanh-Van and Vo, T Bich-Ngoc and Gwon, Young-Ju and Lee, Ho-Kyung and Lee, Sang-Wha},
  journal={ACS Applied Nano Materials},
  volume={7},
  number={17},
  pages={21114--21123},
  year={2024},
  publisher={ACS Publications},
  doi={10.1021/acsanm.4c04315}
}

@article{sebastianella2026organic,
  title={Organic solar cells based on aqueous polymer nanoparticles: an effective approach to remove residual surfactant},
  author={Sebastianella, Gioacchino Calandra and Villafiorita-Monteleone, Francesca and Ferretti, Anna Maria and Corticelli, Franco and Ragona, Vincenzo and Zappia, Stefania and Barbieri, Andrea and Candini, Andrea and Camaioni, Nadia and Tinti, Francesca},
  journal={Solar Energy Materials and Solar Cells},
  volume={302},
  pages={114372},
  year={2026},
  publisher={Elsevier},
  doi={10.1016/j.solmat.2026.114372}
}

@article{fiber_lito,
author = {Kostovski, Gorgi and Stoddart, Paul R. and Mitchell, Arnan},
title = {The Optical Fiber Tip: An Inherently Light-Coupled Microscopic Platform for Micro- and Nanotechnologies},
journal = {Advanced Materials},
volume = {26},
number = {23},
pages = {3798-3820},
doi = { 10.1002/adma.201304605},
year = {2014}
}

@article{135-van,
  title={Wavelength-scanned surface-enhanced Raman excitation spectroscopy},
  author={McFarland, Adam D and Young, Matthew A and Dieringer, Jon A and Van Duyne, Richard P},
  journal={The Journal of Physical Chemistry B},
  volume={109},
  number={22},
  pages={11279--11285},
  year={2005},
  publisher={ACS Publications},
  doi={10.1021/jp050508u}
}

@article{p2photonlit,
  title={Fiber-optic SERS probes fabricated using two-photon polymerization for rapid detection of bacteria},
  author={Kim, Jang Ah and Wales, Dominic J and Thompson, Alex J and Yang, Guang-Zhong},
  journal={Advanced Optical Materials},
  volume={8},
  number={9},
  pages={1901934},
  year={2020},
  publisher={Wiley Online Library},
  doi={10.1002/adom.201901934}
}

@article{pnanoimprint,
  title={Nanoimprinted optical fibres: Biotemplated nanostructures for SERS sensing},
  author={Kostovski, Gorgi and White, DJ and Mitchell, Arnan and Austin, MW and Stoddart, PR},
  journal={Biosensors and Bioelectronics},
  volume={24},
  number={5},
  pages={1531--1535},
  year={2009},
  publisher={Elsevier},
  doi={10.1016/j.bios.2008.10.016}
}

@article{-prev1-gao2025emerging,
  title={Emerging frontiers in SERS-integrated optical waveguides: advancing portable and ultra-sensitive detection for trace liquid analysis},
  author={Gao, Danheng and Liu, Jiahao and Liu, Xiao and He, Kang and Ma, Zhanyu and Liu, Huan and Wang, Jihou and Zhang, Qihan and Huang, Zhaonan and Luo, Meng and others},
  journal={Light: Science \& Applications},
  volume={14},
  number={1},
  pages={389},
  year={2025},
  publisher={Nature Publishing Group UK, London},
  doi={10.1002/jrs.70058}
}

@article{p-rev2,
  title={Lab-on-fiber technology: Towards engineered SERS optrodes},
  author={Pisco, M and Quero, G and Cutolo, MA and Janneh, M and Spaziani, S and Cusano, A},
  journal={APL Photonics},
  volume={11},
  number={4},
  year={2026},
  publisher={AIP Publishing},
  doi={10.1063/5.0307589}
}

@article{citrate-background,
  title = {Background-Free, Label-Free, and Reproducible SERS via Plasma--Halide-Engineered Gold Nanoparticles},
  author = {Chiu, Yen Ling and Chen, Ya Chi and Urtecho Navas, Loid Elizabeth and Chiang, Wei-Hung},
  journal = {ACS Measurement Science Au},
  year = {2026},
  publisher = {ACS Publications},
  doi = {10.1021/acsmeasuresciau.5c00196},

}

@article{plasma-NPs-SERS,
  title={Plasma-assisted synthesis of surfactant-free and D-fructose-coated gold nanoparticles for multiple applications},
  author={Yasin, Hafiz M and Ahmed, W and Rehman, NU and Majd, Abdul and Alkhedher, Mohammad and Tag El Din, ElSayed M},
  journal={Materials},
  volume={15},
  number={21},
  pages={7579},
  year={2022},
  publisher={MDPI},
  doi={10.3390/ma15217579}
}

@article{hassan2015making,
  title = {Making sense of Brownian motion: colloid characterization by dynamic light scattering},
  author = {Hassan, Puthusserickal A and Rana, Suman and Verma, Gunjan},
  journal = {Langmuir},
  volume = {31},
  number = {1},
  pages = {3--12},
  year = {2015},
  publisher = {ACS Publications},
  doi={10.1021/la501789z}
}

@article{stretchedexp1,
  title = {Stability and Anomalous Aggregation in Suspensions of Polymer-Grafted Nanoparticles},
  author = {Abdi, Masoud and Amirsadri, David and Andreu, Irene and Poling-Skutvik, Ryan},
  journal = {Macromolecules},
  volume = {58},
  number = {22},
  pages = {12154},
  year = {2025},
  doi={10.1021/acs.macromol.5c02667}
}

@article{stretchedexp2,
  title = {Effects of polydispersity on the glass transition dynamics of aqueous suspensions of soft spherical colloidal particles},
  author = {Behera, Sanjay Kumar and Saha, Debasish and Gadige, Paramesh and Bandyopadhyay, Ranjini},
  journal = {Physical Review Materials},
  volume = {1},
  number = {5},
  pages = {055603},
  year = {2017},
  publisher = {APS},
  doi={10.1103/PhysRevMaterials.1.055603}
}

@article{wang2019shell,
  title = {Shell thickness-dependent Au@ Ag nanoparticles aggregates for high-performance SERS applications},
  author = {Wang, Kaiqiang and Sun, Da-Wen and Pu, Hongbin and Wei, Qingyi},
  journal = {Talanta},
  volume = {195},
  pages = {506--515},
  year = {2019},
  publisher = {Elsevier},
  doi={10.1016/j.talanta.2018.11.057}
}

@article{aptes20223,
  title = {3-Aminopropyltriethoxysilane (APTES) deposition methods on oxide surfaces in solution and vapor phases for biosensing applications},
  author = {Sypabekova, Marzhan and Hagemann, Aidan and Rho, Donggee and Kim, Seunghyun},
  journal = {Biosensors},
  volume = {13},
  number = {1},
  pages = {36},
  year = {2022},
  publisher = {MDPI},
  doi= {10.3390/bios13010036}
  
}

@article{7pc-cover,
  title = {Effect of surface coverage of gold nanoparticles on the refractive index sensitivity in fiber-optic nanoplasmonic sensing},
  author = {Wu, Wei-Te and Chen, Chien-Hsing and Chiang, Chang-Yue and Chau, Lai-Kwan},
  journal = {Sensors},
  volume = {18},
  number = {6},
  pages = {1759},
  year = {2018},
  publisher = {MDPI},
  doi={10.3390/s18061759}
}

@article{dos2024localized,
  title = {From localized to propagating surface plasmon resonances in Au nanoparticle-coated optical fiber sensors and its implications in biosensing},
  author = {dos Santos, Paulo SS and Mendes, Jo{\~a}o P and P{\'e}rez-Juste, Jorge and Pastoriza-Santos, I and De Almeida, Jose MMM and Coelho, Lu{\'\i}s CC},
  journal = {Photonics Research},
  volume = {12},
  number = {10},
  pages = {2166--2177},
  year = {2024},
  publisher = {Chinese Laser Press and Optica Publishing Group},
  doi={10.1364/PRJ.518181}
}

@article{106lod,
  title = {Photonic bandgap influence on the SERS effect in metal-dielectric colloidal crystals optical fiber probe},
  author = {Sansone, Lucia and Campopiano, Stefania and Pannico, Marianna and Giordano, Michele and Musto, Pellegrino and Iadicicco, Agostino},
  journal = {Sensors and Actuators B: Chemical},
  volume = {345},
  pages = {130149},
  year = {2021},
  publisher = {Elsevier},
  doi={10.1016/j.snb.2021.130149}
}

@article{Aptes1miranda2020facile,
  title = {Facile synthesis of an aminopropylsilane layer on Si/SiO2 substrates using ethanol as APTES solvent},
  author = {Miranda, Adelaide and Mart{\'\i}nez, Lidia and De Beule, Pieter AA},
  journal = {MethodsX},
  volume = {7},
  pages = {100931},
  year = {2020},
  publisher = {Elsevier},
  doi={10.1016/j.mex.2020.100931}
}

@article{10-8liu2019simple,
  title = {Simple and low-cost plasmonic fiber-optic probe as SERS and biosensing platform},
  author = {Liu, Yun and Guang, Jianye and Liu, Chuan and Bi, Sheng and Liu, Qiang and Li, Ping and Zhang, Ning and Chen, Shimeng and Yuan, Huizhen and Zhou, Dapeng and others},
  journal={Advanced Optical Materials},
  volume={7},
  number={19},
  pages={1900337},
  year={2019},
  publisher={Wiley Online Library},
  doi={10.1002/adom.201900337}
}

@article{lyu2024sers,
  title = {SERS biosensors for liquid biopsy towards cancer diagnosis by detection of various circulating biomarkers: current progress and perspectives},
  author = {Lyu, Nana and Hassanzadeh-Barforoushi, Amin and Rey Gomez, Laura M and Zhang, Wei and Wang, Yuling},
  journal = {Nano convergence},
  volume = {11},
  number = {1},
  pages = {22},
  year = {2024},
  publisher = {Springer},
  doi={10.1186/s40580-024-00428-3}
}

@book{palik1985handbook,
  title={Handbook of Optical Constants of Solids},
  editor={Palik, Edward D.},
  year={1985},
  publisher={Academic Press},
  address={Orlando, FL}
}

@article{johnson1972optical,
  title={Optical Constants of the Noble Metals},
  author={Johnson, Peter B. and Christy, Robert W.},
  journal={Physical Review B},
  volume={6},
  number={12},
  pages={4370--4379},
  year={1972},
  publisher={American Physical Society},
  doi={10.1103/PhysRevB.6.4370}
}

@article{xuan2022synthesis,
  title = {Synthesis of stabilizer-free, homogeneous gold nanoparticles by cold atmospheric-pressure plasma jet and their optical sensing property},
  author = {Xuan, Le Thi Quynh and Nguyen, Linh Nhat and Dao, Nguyen Thuan},
  journal = {Nanotechnology},
  volume = {33},
  number = {10},
  pages = {105603},
  year = {2022},
  publisher = {IOP Publishing},
  doi={10.1088/1361-6528/ac3c7f}
}

@article{lod0,
  title={Nanogap-engineered core-shell-like nanostructures for comprehensive SERS analysis},
  author={Suster, Mihai C and Szymańska, Aleksandra and Antosiewicz, Tomasz J and Kr{\'o}likowska, Agata and Wr{\'o}bel, Piotr},
  journal={ACS applied materials \& interfaces},
  volume={17},
  number={15},
  pages={23076--23093},
  year={2025},
  publisher={ACS Publications},
  doi={10.1021/acsami.5c00716}
}

@article{lin2022microfluidic,
  title={Microfluidic plasma-based continuous and tunable synthesis of Ag--Au nanoparticles and their SERS properties},
  author={Lin, Liangliang and Li, Xuanhe and Gao, Haiyan and Xu, Hujun and Starostin, Sergey A and Ostrikov, Kostya Ken and Hessel, Volker},
  journal={Industrial \& Engineering Chemistry Research},
  volume={61},
  number={5},
  pages={2183--2194},
  year={2022},
  publisher={ACS Publications},
  doi={10.1021/acs.iecr.1c04048}
}

@article{andrade2010multilayer,
  title={Multilayer silver nanoparticles-modified optical fiber tip for high performance SERS remote sensing},
  author={Andrade, Gustavo FS and Fan, MeiKun and Brolo, Alexandre G},
  journal={Biosensors and Bioelectronics},
  volume={25},
  number={10},
  pages={2270--2275},
  year={2010},
  publisher={Elsevier},
  doi = {10.1016/j.bios.2010.03.007},
}

@article{lod0-2,
  title={Highly sensitive detection of clenbuterol in animal urine using immunomagnetic bead treatment and surface-enhanced Raman spectroscopy},
  author={Cheng, Jie and Su, Xiao-Ou and Wang, Shi and Zhao, Yiping},
  journal={Scientific reports},
  volume={6},
  number={1},
  pages={32637},
  year={2016},
  publisher={Nature Publishing Group UK, London},
  doi={10.1038/srep32637}
}

@article{michieli2020optimal,
  title={Optimal geometry for plasmonic sensing with non-interacting Au nanodisk arrays},
  author={Michieli, Niccolo and Balasa, Ionut Gabriel and Kalinic, Boris and Cesca, Tiziana and Mattei, Giovanni},
  journal={Nanoscale Advances},
  volume={2},
  number={8},
  pages={3304--3315},
  year={2020},
  publisher={The Royal Society of Chemistry},
  doi={10.1039/d0na00208a}
}

@article{michota2003surface,
  title={Surface-enhanced Raman scattering (SERS) of 4-mercaptobenzoic acid on silver and gold substrates},
  author={Michota, A and Bukowska, J},
  journal={Journal of Raman Spectroscopy},
  volume={34},
  number={1},
  pages={21--25},
  year={2003},
  publisher={Wiley Online Library},
  doi={10.1002/jrs.928}
}

\onecolumn

\setcounter{section}{0}
\setcounter{figure}{0}
\setcounter{table}{0}
\setcounter{equation}{0}

\renewcommand{\thesection}{S\arabic{section}}
\renewcommand{\thefigure}{S\arabic{figure}}
\renewcommand{\thetable}{S\arabic{table}}
\renewcommand{\theequation}{S\arabic{equation}}

\renewcommand{\theHsection}{supp.\arabic{section}}
\renewcommand{\theHfigure}{supp.\arabic{figure}}
\renewcommand{\theHtable}{supp.\arabic{table}}
\renewcommand{\theHequation}{supp.\arabic{equation}}

\section*{Supporting Information}

\section{Plasma nanoparticles}

\begin{figure}[htbp]
    \centering
    \includegraphics[width=1\linewidth, trim=0 0 2cm 2cm, clip]{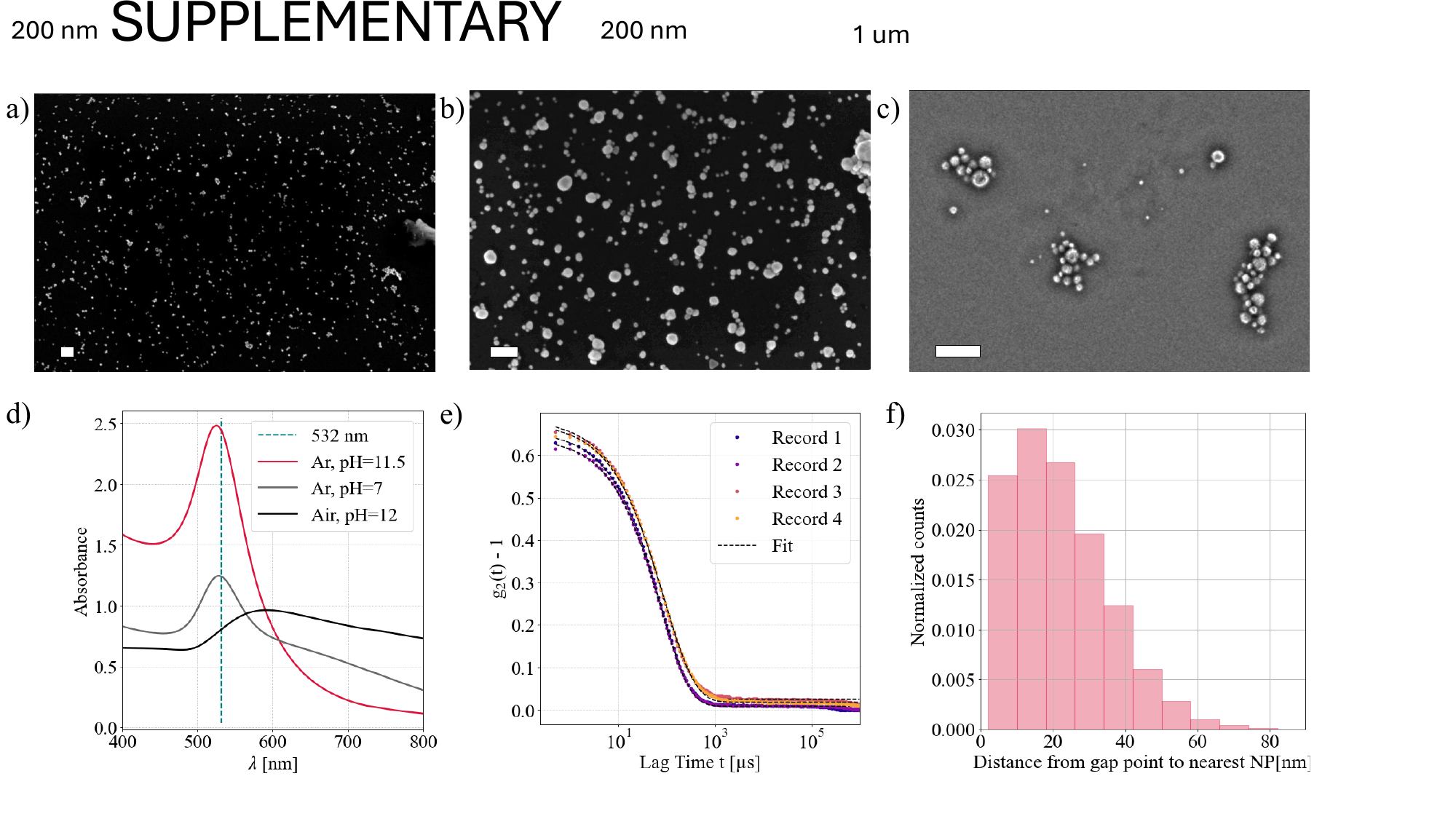}
    \caption{(a--c) SEM images of the NPs produced with a plasma sustained by (a) Ar gas and a solution at pH 11.5 (scale bar: 200 nm), (b) Ar gas and a solution at pH 7 (scale bar: 200 nm), and (c) treatment without additional gas, solution at pH 12 (scale bar: 1~$\mu$m).
    (d) Absorption spectra of the NPs. The NPs produced with Ar gas at pH 11.5 showed an intense absorption peak matching the excitation wavelength (532 nm), they were therefore selected for SERS through the fiber application.
    (e) Autocorrelation function obtained by dynamic light scattering measurements fitted with a stretched exponential decay.
    (f) Distance map of NPs on fiber: for every pixel without NPs, the distance to the closest NP is calculated.}
    \label{Supp_fig}
\end{figure}

Different pH values were tested to optimize and compare the effects of the different plasma operating conditions (flux of argon gas or treatment under ambient air conditions) and neutral versus basic solutions (Figure S1a-d). 
We took into consideration the resulting NP morphology (SEM images in figure \ref{Supp_fig}a-c) and the optical properties (absorption spectra in figure \ref{Supp_fig}d with corresponding data in table \ref{tab:UVvisfit}). The sample produced with argon gas and the precursor solution at pH of 11.5 had a sharp resonance peak at 532 nm, whereas with a pH lowered to 7 the intensity of the resonance decreases. We performed a Gaussian+constant fit in the region of 40 nm width centered on the maximum obtaining the parameters in table \ref{tab:UVvisfit}. In the case of treatment in air, without additional gases, the resonance intensity decreased, the surface plasmon resonance was redshifted and the SEM image showed a significant aggregation.\\
We chose the receipt with the basic precursor solution treated with the argon plasma and we evaluated the NP size by Dynamic light scattering (DLS) measurement (figure \ref{Supp_fig}e), fitting the autocorrelation function with a stretched exponential function obtaining the fit parameters and the hydrodynamic radius $R_H$ in table \ref{tab:dls}.
\\
We analyzed the electrical properties of the NPs via z potential measurements in table \ref{Tab:zpot}. We derived the z potential $\zeta$ from the mobility $\mu$ via Henry's equation.
Exploiting the NP negative charge, we attached them to the fiber facet and we took the SEM image, obtaining the distance map color-coding every pixel according to the distance to the closest NP edge. We converted the distance map into the histogram in figure \ref{Supp_fig}f and we calculated that the probability of one analyte molecule randomly placed on the fiber facet to be within 5 nm from the closest NP is about 9\%. \\
To estimate the surface coverage $9\pm2$\%, instead, we evaluated the ratio between the number within the NPs and outside them, averaging 4 estimations obtained from each quadrant of figure \ref{Supp_fig}. 
\begin{table}[htbp]
  \centering
  \begin{minipage}[t]{0.48\textwidth}
    \centering
    \begin{tabular}{|c|c|c|}
      \hline
      Record & $\zeta$ [mV] & $\mu$ [$\mu$m cm/Vs] \\ \hline
      1 & -26.4 & -2.069 \\
      2 & -33.8 & -2.653 \\ 
      3 & -36.4 & -2.850 \\ \hline
      Mean $\pm$ std & -32 $\pm$ 5 & -2.5 $\pm$ 0.4 \\ \hline
    \end{tabular}
    \captionof{table}{Electrical properties of NPs: Z potential $\zeta$ and mobility $\mu$.}
    \label{Tab:zpot}
  \end{minipage}
  \hfill
  \begin{minipage}[t]{0.48\textwidth}
    \centering
    \begin{tabular}{|l|c|c|}
      \hline
      Parameter & Ar, pH=11.5 & Ar, pH=7 \\
      \hline
      $A$ & $1.5 \pm 0.2$ & $0.53 \pm 0.06$ \\
      $\lambda_{SPR}$ [nm] & $524.68 \pm 0.04$ & $528.91 \pm 0.04$ \\
      $\sigma_{\lambda_{SPR}}$ [nm] & $29 \pm 2$ & $24 \pm 2$ \\
      $C$ & $1.0 \pm 0.2$ & $0.71 \pm 0.06$ \\
      $\text{Abs}(\lambda_{SPR})$ & $2.483 \pm 0.001$ & $1.2463 \pm 0.0006$ \\
      \hline
    \end{tabular}
    \captionof{table}{Gaussian + constant fit parameters extracted from the absorbance curve in figure \ref{Supp_fig}d: Gaussian amplitude $A$, mean $\lambda_{SPR}$, standard deviation $\sigma_{\lambda_{SPR}}$ and addictive constant $C$. The absorbance at the surface plasmon resonance wavelength is Abs ($\lambda_{SPR}$).}
    \label{tab:UVvisfit}
  \end{minipage}
\end{table}

\begin{table}[htbp]
\centering
\begin{tabular}{|c|cccc|c|}
\hline
Record & Record 1 & Record 2 & Record 3 & Record 4 & Average $\pm$ STD \\
\hline
$A$ & 0.649 $\pm$ 0.002 & 0.633 $\pm$ 0.001 & 0.660 $\pm$ 0.002 & 0.660 $\pm$ 0.002 & 0.65 $\pm$ 0.01 \\
$\tau$ [$\mu$s] & 153 $\pm$ 1 & 151.4 $\pm$ 0.7 & 170 $\pm$ 1 & 180 $\pm$ 1 & 160 $\pm$ 10 \\
$\beta$ & 0.714 $\pm$ 0.005 & 0.720 $\pm$ 0.004 & 0.688 $\pm$ 0.006 & 0.675 $\pm$ 0.005 & 0.70 $\pm$ 0.02 \\
$B$ & 0.0086 $\pm$ 0.0004 & 0.0092 $\pm$ 0.0003 & 0.0253 $\pm$ 0.0005 & 0.0188 $\pm$ 0.0004 & 0.016 $\pm$ 0.008 \\
$R_H$ [nm] & 32.5 $\pm$ 0.2 & 32.0 $\pm$ 0.2 & 37.3 $\pm$ 0.3 & 40.4 $\pm$ 0.3 & 36 $\pm$ 4 \\
\hline
\end{tabular}
\caption{Fit parameters extracted from the DLS measurements: coherence factor $A$, the relaxation time $\tau$, the stretching exponent $\beta$ and the baseline $B$. The hydrodynamic radius $R_H$ is extracted from the fit parameters. The last column shows the average and the standard deviation of the four records.}
\label{tab:dls}
\end{table}

\section{Simulations}

\begin{figure}[h]
  \centering
  \includegraphics[width=1\linewidth, trim=0 3.5cm 0cm 0cm, clip]{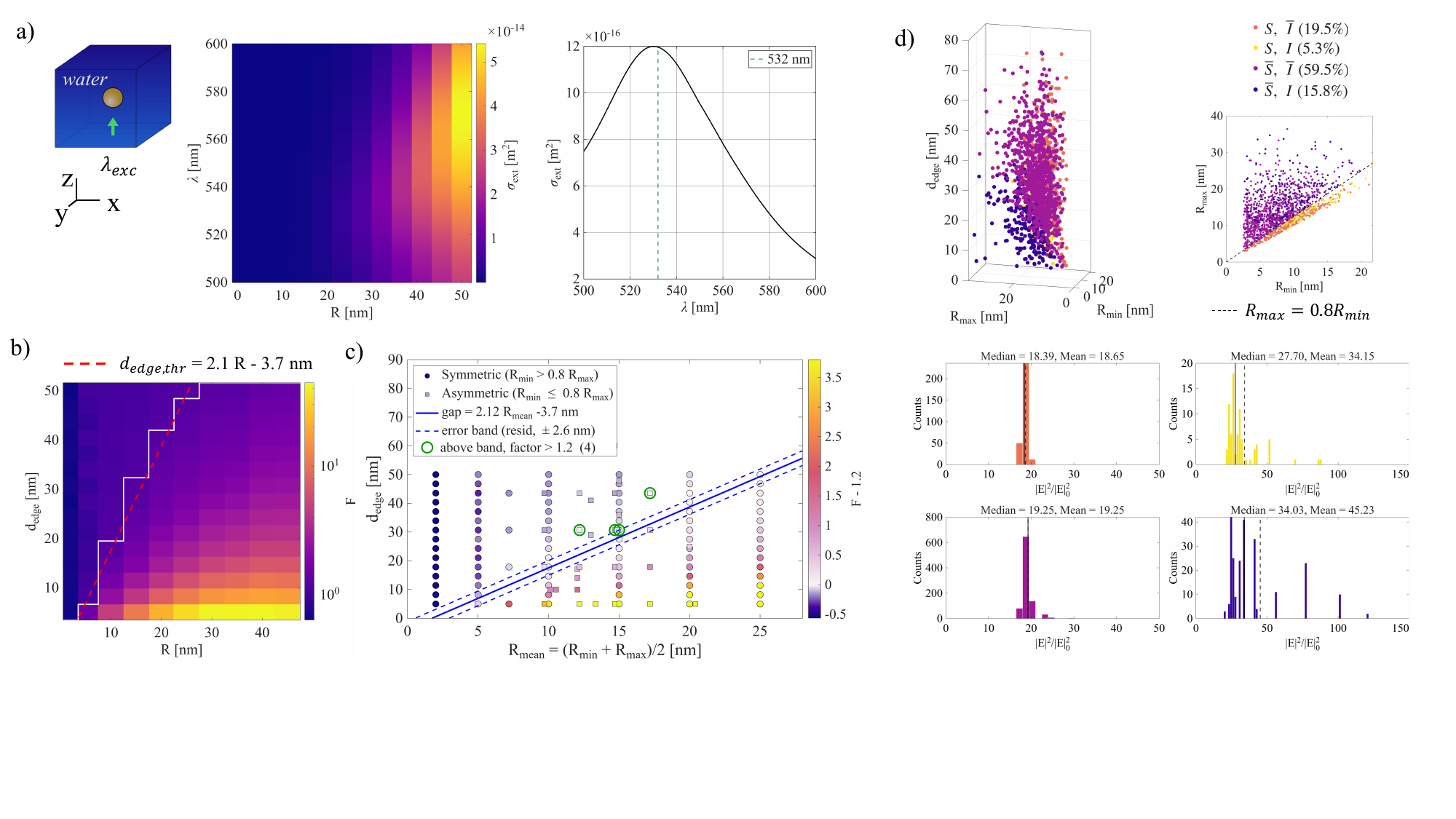}
  \caption{a) Sketch of single particle in water simulation, together with the $\sigma_{ext}$ map at different radius values. On the right, the $\sigma_{ext}$ spectrum obtained with a weighted average using NP size distribution histogram extracted from SEM image analysis. b) Map of the interaction factor obtained in the symmetric dimers simulations. The white line confines the configuration with enhancement factor higher and lower than the threshold 1.1. The red dashed line represents the linear fit performed. c) Interaction factor of simulated dimers as a function of $R_\mathrm{mean} = (R_\mathrm{min}+R_\mathrm{max})/2$ and edge-to-edge gap $d_\mathrm{edge}$. Circles: symmetric dimers ($R_\mathrm{min} > 0.8\,R_\mathrm{max}$); squares: asymmetric dimers. Color: $F - 1.2$, with white corresponding to the threshold $F = 1.2$. Solid line: $d_\mathrm{edge} = 2.1\,R_\mathrm{mean} - $\SI{3.7}{\nano\meter}; dashed lines: uncertainty band. Green rings mark the two dimers lying above the band with $F > 1.2$. d) Representation of the experimental parameters of the dimers in the ($R_{max}$, $R_{min}$, $d_{edge}$) space, colored by $S\bar I$, $SI$, $\bar S\bar I$ and $\bar SI$ definitions. On the right, a projection on the ($R_{max}$, $R_{min}$) plane. Below, the histograms of the 4 populations, with median and mean values.}
  \label{figma:S_gap_vs_R}
\end{figure}

To compute the absorption spectra, we calculated the absorption ($\sigma_{abs}$) and scattering ($\sigma_{scatt}$) cross-sections of single NPs immersed in water ($n_{water}=1.33$), for different radius values. Then, the extinction cross section ($\sigma_{ext}$) was computed as the sum of $\sigma_{abs}$ and $\sigma_{scatt}$ (Figure \ref{figma:S_gap_vs_R}a). To account for sample polydispersity, the spectra across individual radii were weighted using the NP size distribution histogram extracted from SEM image analysis.\\

To study the interactions occurring in the case of dimers on silica substrate, NPs couples were simulated.
For symmetric dimers, the whole parameter space was simulated, changing the radius values with steps of 5nm and $d_{edge}$ values with a step of about 3 nm. To study the asymmetric dimers' behavior, we simulated a subset of the parameter space, to cover the majority of the experimental configurations. Considering the distribution of the asymmetric dimers ($R_{min} < 0.8 R_{max}$), we selected a value corresponding to the 50$^{th}$ percentile of the $R_{min}$ distribution (6.4 nm) and the 50$^{th}$ percentile of $d_{edge}$ distribution (31 nm). Starting from there, we defined a grid with 5 nm step in radius and 13 nm in $d_{edge}$. In the asymmetric case, the field intensity enhancement value was computed on both particles, and the maximum value was considered as the representative enhancement of the dimer. In some of the maps shown in figures, we applied a spline interpolation for visualization purposes through Matlab \textit{griddedInterpolant} function.\\

Two NPs forming a dimer are considered electromagnetically coupled when the near-field enhancement they produce differs measurably from that of an isolated NP. To study this, we defined an \emph{interaction factor} ($F$) as  the intensity enhancement of each dimer configuration normalized to the intensity enhancement of an isolated NP of identical size ($F=\frac{|E_{dimer}|^2/|E_0|^2}{|E_{isolated}|^2/|E_0|^2}$). We consider dimers with $F$>1.2 as interacting NPs. Starting from the symmetric configurations, for each radius $R$, a critical gap ($d_{edge,thr}$) was extracted from the normalized maps, as the maximum simulated $d_{edge}$ at which $F$ remained greater than or equal to the 1.2 threshold. A linear fit was then applied to model the relationship between $d_{edge,thr}$ and $R$ (Figure \ref{figma:S_gap_vs_R}b), to discriminate between interacting and non-interacting configurations ($d_{edge,thr}=2.1R-3.7$ nm, Figure \ref{figma:S_gap_vs_R}b) . In particular, we tested whether the condition found in the symmetric case approximates the behavior of asymmetric dimers well ($R_\mathrm{min} \le 0.8R_\mathrm{max}$), considering their $R_{mean}=(R_{max}+R_{min})/2$ value. In this case, the reference was the isolated particle with the same radius as the NP exhibiting the maximum enhancement. We defined an uncertainty band for the linear relation extracted in the symmetric case, as the fitted line shifted by $\pm\sigma$, with $\sigma = {2.6}{\text{ nm}}$ the root mean square of the fit residuals (dashed lines in Fig.\ref{figma:S_gap_vs_R}c). A dimer is counted as a violation of the rule only if it lies outside the band. Figure \ref{figma:S_gap_vs_R}c reports every simulated dimer as a marker at $(R_\mathrm{mean}, d_\mathrm{edge})$. Circles denote symmetric dimers ($R_\mathrm{min} > 0.8\,R_\mathrm{max}$), while squares denote asymmetric dimers ($R_\mathrm{min} \le 0.8\,R_\mathrm{max}$). The marker color encodes the difference of the $F$ and the 1.2 threshold. Dimers below the lower dashed line have $F$ above 1.2, and $F$ increases as $d_\mathrm{edge}$ decreases. Dimers above the upper dashed line have $F < 1.2$, i.e.\ they behave as two independent NPs. The asymmetric dimers fall on the same boundary as the symmetric ones: of the 29 simulated asymmetric dimers, only four violates the rule, with an intensity enhancement of 1.26, 1.23, 1.21, 1.23 (green ring). We considered this error as negligible.\\

To reconstruct the intensity enhancement of the system, each experimental dimer, characterized by their measured minimum ($R_{min}$) and maximum ($R_{max}$) radii and interparticle gap ($d_{edge}$), was assigned a theoretical field enhancement value corresponding to its specific geometry by matching it to the appropriate simulated cases. Based on the interaction conditions and on the $R_{min}/R_{max}$ ratio, dimers were classified as symmetric and non interacting ($S\bar I$, 19.5$\%$), symmetric and interacting ($SI$, 5.3$\%$), not symmetric and not interacting ($\bar S\bar I$, 59.53$\%$) and asymmetric and interacting ($\bar SI$, 15.8$\%$) (Figure \ref{figma:S_gap_vs_R}d). Each pair was assigned one $|E|^2/|E_0|^2$ value taken from the FDTD simulations, according to its classification. For non-interacting dimers ($S$ and $\bar S$), the single NP enhancement of the nearest simulated radius was assigned. Only the particle with the higher enhancement was counted, so each couple contributes one value. For symmetric interacting pairs, the value was read from the simulated symmetric dimer enhancement map, at the grid point nearest to ($d_{edge}$, $R_{mean}$). For asymmetric interacting pairs, the value was taken from the nearest simulated asymmetric dimer in the ($R_{min}, R_{max}, d_{edge}$) space through euclidean distance. In figure \ref{figma:S_gap_vs_R}d, the distributions of the intensity enhancement values for each group is shown, with their median and mean values.

\section{SERS measurements}
We used the nanostructured optical probes to perform SERS measurements on R6G solutions at concentration ranging from $10^{-9}$ \textsc{M} to $10^{-4}$ \textsc{M}. We processed the spectra by baseline subtraction and normalization in the region [\SI{1000}{\per\centi\meter}, \SI{1250}{\per\centi\meter}] and we evaluated for each Raman peak the signal to noise ratio (SNR), where the noise level STD=9.5$\cdot10^{-5}$ was measured as the standard deviation in the regions [1400 cm$^{-1}$, 1480cm$^{-1}$], [1670cm$^{-1}$, 1800cm$^{-1}$] and [1270cm$^{-1}$, 1290cm$^{-1}$] where there are no Raman peaks. Dividing the peak intensity by the noise level, we obtained the signal to noise ratio in table \ref{tab:sers-r6g}. We evaluated the linear regression of the SERS intensity with the logarithm of the R6G concentration in the concentration range [$10^{-7}$ \textsc{M}, $10^{-5}$\textsc{M}] with the linear fit $y=mx+q$ returning the parameters in table \ref{tab:sers-r6g}. Projecting the intersection with $y=0$, we obtained [R6G]$_{0}$, the concentration of R6G at which we expect null intensity of the SERS peaks.\\

\begin{table}[h]
\centering
\begin{tabular}{|c|c|c|c|c|}
\hline
Peak {[}cm$^{-1}${]} & SNR & q   {[}$\times 10^{-2}${]} & m   {[}$\times 10^{-3}${\textsc{m}$^{-1}$]} & [R6G]$_{0}$ {[}$\times10^{-8}$ M{]}\\ \hline
1312                 & 9   & 1.23 ± 0.05                 & 1.63 ± 0.07                 & 2.8 ± 0.2             \\ 
1364                 & 18  & 2.22 ± 0.05                 & 2.92 ± 0.07                 & 2.6 ± 0.2             \\ 
1511                 & 19  & 2.52 ± 0.03                 & 3.34 ± 0.04                 & 2.8 ± 0.1             \\ 
1576                 & 15  & 2.06 ± 0.03                 & 2.73 ± 0.05                 & 2.9 ± 0.1             \\ 
1652                 & 19  & 2.79 ± 0.02                 & 3.64 ± 0.04                 & 2.1 ± 0.1             \\ \hline
\end{tabular}
\caption{Peaks of interest of R6G with their signal to noise ratio with the noise level calculated as the standard deviation in the regions without peaks, intercept $q$ and slope $m$ of the linear fit on the data of peak intensity as the function of R6G concentration, limit of detection obtained as the intersection of the fit line with the x axis: the concentration at which we expect null intensity of the peak.}\label{tab:sers-r6g}
\end{table}

\end{document}